\documentclass[preprint]{ptephy_v2}
\usepackage{amsmath,amssymb,bm}
\usepackage{float}
\usepackage{placeins}
\usepackage{hyperref}
\usepackage{braket}

\preprintnumber{XXXX-XXXX}
\newcommand{\Tr}{\operatorname{Tr}}

\begin{document}

\title{Hartree-Fock-Bogoliubov and symmetry restoration with localized Gaussian basis functions}
\author[1]{Masaaki Kimura}
\author[2,3]{Dae Ik Kim}
\author[4,1]{Yasutaka Taniguchi}
\affil[1]{RIKEN Nishina Center, Wako, Saitama 351-0198, Japan}
\affil[2]{Department of Physics, Pusan National University, Busan, 46241, Korea}
\affil[3]{Center for Exotic Nuclear Studies, Institute for Basic Science, Daejeon, 34126, Korea}
\affil[4]{Department of Computer Science, Fukuyama University, Fukuyama, Hiroshima 729-0292, Japan}
\begin{abstract}
  We extend the Hartree-Fock with localized Gaussians (LGs)
  [PTEP 2024, 093D01] to the Hartree-Fock-Bogoliubov (HFB).
  We expand the quasiparticle wave functions in deformed LGs and
  optimize the Gaussian centers together with the Bogoliubov amplitudes.
  We show how to vary the centers of LGs while preserving the anticommutation
  relations of the quasiparticle operators.
  We also formulate parity, angular momentum,
  and particle-number projection in the LG basis.
  We apply the method to oxygen and calcium isotopes using the Gogny
  D1S interaction. With only 100 LGs, we obtain energies below those of
  previous HFB calculations in a harmonic oscillator basis.
  The LG basis imposes no spatial symmetry on the intrinsic state.
  We illustrate this feature by studying octupole deformation in
  $^{20}$Ne and comparing axial and nonaxial octupole deformations in
  $^{60}$Ca and $^{80}$Zr before and after symmetry restoration.
\end{abstract}
\subjectindex{xxxx, xxx}
\maketitle

\section{Introduction}
In our previous work \cite{KimuraTaniguchi2024}, we introduced a framework which describes the single-particle
wave function as a superposition of localized Gaussians (LGs). The positions and momenta
of the LGs and the coefficients of the superposition are both determined by the energy
variation. The former naturally extends the wave packet models such as antisymmetrized
molecular dynamics (AMD) \cite{KanadaEnyo2003,KanadaEnyo2012,Kimura2016} and fermionic molecular dynamics (FMD)
\cite{Feldmeier1990,Feldmeier1995}, while the latter is the Hartree-Fock (HF) equation. In the numerical calculations
of oxygen, calcium isotopes and ${}^{100}\mathrm{Sn}$ with the Gogny D1S interaction, the framework
yielded larger binding energies than AMD and gave the results consistent with or even better than the
Hartree-Fock(-Bogoliubov) calculations with the harmonic oscillator (HO) basis.

At the end of Ref.~\cite{KimuraTaniguchi2024}, we listed several extensions of the framework. In this paper,
we report three of them: (1) the use of deformed LGs, (2) the introduction of the pairing
correlations by the Hartree-Fock-Bogoliubov (HFB) method, and (3) the parity, angular
momentum and particle number projections.

The main result of this work is the analytic HFB energy gradient with respect
to the individual complex centers of the LGs. Varying the centers changes the
overlap matrix of the basis and thereby the conditions on the Bogoliubov
amplitudes in that basis. Section~\ref{sec:lg-variation} derives the
contribution of the changing overlap to the energy gradient at the HFB solution.

In addition to the formulation, we demonstrate several numerical applications
of the present framework. We revisit the
oxygen and calcium isotopes studied in our previous work and examine the
efficiency of the LG basis. We also present examples
of octupole deformation in $^{20}$Ne, $^{60}$Ca, and
$^{80}$Zr to illustrate the flexibility of the LG basis in describing
various nuclear shapes and cluster configurations.

The paper is organized as follows. Section~\ref{sec:hfb} introduces the deformed LG basis
and formulates the HFB method in that basis. Section~\ref{sec:projection} explains the
projected kernels used for symmetry restoration and the generator coordinate method (GCM).
Section~\ref{sec:results} presents the numerical calculations, and the
last section summarizes this study. The matrix elements
and the derivations of the formulas are given in the appendices.

\section{Hartree-Fock-Bogoliubov with localized Gaussians}\label{sec:hfb}
\subsection{Deformed localized Gaussian basis}
As in our previous work~\cite{KimuraTaniguchi2024}, we expand the single-particle wave functions in LGs,
\begin{equation}\label{eq:gaussian}
  \braket{\bm r|p}:=\prod_{a=x,y,z}
  \left(\frac{2\nu_a}{\pi}\right)^{1/4}
  \exp\left\{-\nu_a\left(r_a-\frac{z_{pa}}{\sqrt{\nu_a}}\right)^2\right\},
  \qquad (p=1,\ldots,n_b).
\end{equation}
The indices $p,q,r,s,\ldots$ run from $1$ to $n_b$, where $n_b$ is the number of LGs.
The widths $\bm\nu=(\nu_x,\nu_y,\nu_z)$ may differ along the three axes
and are common to all LGs.
This choice allows an efficient description of nuclear quadrupole deformation~\cite{Kimura2004}.
The complex-valued three-dimensional vector $\bm z_p$ represents the average position
and momentum of the LG.

The overlap matrix of the LGs has the same form as Eq.~(6) of Ref.~\cite{KimuraTaniguchi2024},
\begin{equation}\label{eq:overlap}
  d_{pq}:=\braket{p|q}=\exp\left\{-\frac{1}{2}(\bm z_p^*-\bm z_q)^2\right\},
\end{equation}
and it does not depend on the Gaussian widths. We omit the isospin label unless the proton and neutron sectors need to be distinguished. Let $P=(p,\sigma)$ label the single-particle states,
with spin $\sigma=\uparrow,\downarrow$. The overlap matrix of each sector is
$D=d\otimes 1_{\rm spin}$.

\subsection{Quasiparticles in the non-orthogonal basis}\label{sec:quasiparticles}
We follow the HFB formulation for non-orthogonal bases by Nakada~\cite{Nakada2006}.
The creation operator $\hat a_P^\dagger$ for $\ket{P}$ satisfies
$\{\hat a_P,\hat a_Q^\dagger\}=D_{PQ}$.
To apply the ordinary Bogoliubov transformation, we first construct an
orthonormal basis by introducing a matrix $X$ satisfying $X^\dagger D X=1$.
For example, the Cholesky factorization
$D=LL^\dagger$ gives $X=(L^\dagger)^{-1}$. The creation operators
of the orthonormal basis are given by
\begin{equation}\label{eq:orthonormal}
  \hat b_k^\dagger:=\sum_P\hat a_P^\dagger X_{Pk},\qquad (k=1,\ldots,2n_b),
\end{equation}
and satisfy $\{\hat b_k,\hat b_l^\dagger\}=\delta_{kl}$.
The quasiparticle operators are defined as usual \cite{RingSchuck},
\begin{equation}\label{eq:qp}
  \hat\beta_\mu^\dagger:=\sum_k\bigl(\widetilde U_{k\mu}\hat b_k^\dagger
  +\widetilde V_{k\mu}\hat b_k\bigr)
  =\sum_P\bigl(U_{P\mu}\hat a_P^\dagger+V_{P\mu}\hat a_P\bigr),
  \qquad U:=X\widetilde U,\quad V:=X^*\widetilde V,
\end{equation}
Hereafter, tildes indicate matrices in the orthonormal basis. The HFB state
$\ket{\Phi}$ is the product of the two vacua, with
$\hat\beta_\mu\ket{\Phi}=0$ in each sector.

For later use, we introduce the generalized density matrix. In the orthonormal basis,
it is defined as
\begin{equation}\label{eq:generalized-density-orthonormal}
  \widetilde{\mathcal R}
  :=\widetilde W\widetilde W^\dagger
  =\begin{pmatrix}
    \widetilde\rho      & \widetilde\kappa   \\
    -\widetilde\kappa^* & 1-\widetilde\rho^*
  \end{pmatrix},
  \qquad
  \widetilde W:=\begin{pmatrix}\widetilde V^*\\ \widetilde U^*\end{pmatrix}.
\end{equation}
Here $\widetilde\rho:=\widetilde V^*\widetilde V^T$ is the density matrix and
$\widetilde\kappa:=\widetilde V^*\widetilde U^T$ is the pairing tensor.
The canonical anticommutation relations require $\widetilde W^\dagger\widetilde W=1$, and hence
$\widetilde{\mathcal R}^{\,2}=\widetilde{\mathcal R}$.
The corresponding generalized density matrix in the LG basis may be defined as
\begin{equation}\label{eq:generalized-density-lg}
  \mathcal R:=\mathcal X\widetilde{\mathcal R}\mathcal X^\dagger
  =\begin{pmatrix}
    \rho      & \kappa            \\
    -\kappa^* & (D^*)^{-1}-\rho^*
  \end{pmatrix},\quad
  \mathcal X:=\operatorname{diag}(X,X^*).
\end{equation}
Here $\rho=X\widetilde\rho X^\dagger=V^*V^T$ and
$\kappa=X\widetilde\kappa X^T=V^*U^T$.
In the LG basis, $\widetilde{\mathcal R}^{\,2}=\widetilde{\mathcal R}$ takes the form
\begin{equation}\label{eq:generalized-density-lg-relation}
  \mathcal R\mathcal D\mathcal R
  =\mathcal X\widetilde{\mathcal R}(\mathcal X^\dagger\mathcal D \mathcal X)\widetilde{\mathcal R}\mathcal X^\dagger
  =\mathcal X\widetilde{\mathcal R}^{\,2}\mathcal X^\dagger
  =\mathcal R,
\end{equation}
where $\mathcal D:=\operatorname{diag}(D,D^*)$.

\subsection{Expectation values of  the one- and two-body operators in the LG basis}
Let $T=\sum_i t_i$ be a one-body operator, and
let $\widetilde t_{kl}=\braket{k|t|l}$ be its single-particle matrix
elements in the orthonormal basis.
The expectation value of $T$ in the HFB vacuum is
\begin{equation}\label{eq:one-body-orthonormal}
  \braket{T}
  =\sum_{kl}\widetilde t_{kl}\braket{\hat b_k^\dagger\hat b_l}
  =\sum_{kl}\widetilde t_{kl}\widetilde\rho_{lk}.
\end{equation}
Then, let $t_{PQ}=\braket{P|t|Q}$ be the matrix elements between LGs.
From Eq.~\eqref{eq:orthonormal}, we obtain $\widetilde t=X^\dagger tX$.
Substituting this  into Eq.~\eqref{eq:one-body-orthonormal}
gives
\begin{equation}\label{eq:one-body-lg}
  \begin{aligned}
    \braket{T}
     & =\sum_{PQ}t_{PQ}\sum_{kl}X_{Ql}\widetilde\rho_{lk}X_{Pk}^*
    =\sum_{PQ}t_{PQ}\rho_{QP}=\Tr(t\rho).
  \end{aligned}
\end{equation}
As an example, we consider the particle-number operator
$\hat N$. Its single-particle matrix in the LG basis
is $D$, so Eq.~\eqref{eq:one-body-lg} gives
\begin{equation}\label{eq:total-particle-number}
  \braket{\hat N}=\Tr(D\rho),
\end{equation}
which is used to impose the particle-number constraints in the HFB variation.

For a two-body operator $V_{\rm 2b}=\sum_{i<j}v_{ij}$, we define the
antisymmetrized LG matrix elements as
\begin{equation}\label{eq:antisymmetrized-lg-matrix-elements}
  v_{PQRS}:=\braket{PQ|v|RS}-\braket{PQ|v|SR}.
\end{equation}
Let $\widetilde v_{klmn}$ be the antisymmetrized matrix elements in the
orthonormal basis. The usual HFB expression for the expectation value is
\begin{equation}\label{eq:two-body-orthonormal}
  \braket{V_{\rm 2b}}=\frac14
  \sum_{klmn}\widetilde v_{klmn}
  \left(2\widetilde\rho_{mk}\widetilde\rho_{nl}
  +\widetilde\kappa_{kl}^*\widetilde\kappa_{mn}\right).
\end{equation}
As in the one-body case, we express these matrix elements in terms of
the LG matrix elements. Each bra index brings a factor of $X^*$,
and each ket index a factor of $X$.
Contracting these factors with $\widetilde\rho$, $\widetilde\kappa$,
and $\widetilde\kappa^\dagger$ gives the expectation value in the LG basis,
\begin{equation}\label{eq:two-body-lg}
  \braket{V_{\rm 2b}}=\frac{1}{2}\Tr(\Gamma\rho)
  +\frac{1}{2}\Tr(\Delta\kappa^\dagger),
\end{equation}
where the mean field $\Gamma$ and the pairing field $\Delta$
are given by
\begin{equation}\label{eq:two-body-fields}
  \Gamma_{PQ}:=\sum_{RS}v_{PRQS}\rho_{SR},\qquad
  \Delta_{PQ}:=\frac{1}{2}\sum_{RS}v_{PQRS}\kappa_{RS}.
\end{equation}
From Eqs.~\eqref{eq:one-body-lg} and \eqref{eq:two-body-lg}, the expectation
value of the Hamiltonian $H=T+V_{\rm 2b}$ is
\begin{equation}\label{eq:hfb-energy}
  \braket{H}=\Tr(t\rho)+\frac{1}{2}\Tr(\Gamma\rho)
  +\frac{1}{2}\Tr(\Delta\kappa^\dagger).
\end{equation}
In the numerical calculations in Sec.~\ref{sec:results}, we use the
Gogny D1S interaction. The matrix elements between LGs are given in
Appendix~\ref{app:matrix}.

\subsection{HFB equation}
Here, we consider the stationary condition for the Bogoliubov amplitudes
at fixed Gaussian centers and widths.
The chemical potentials $\lambda_\alpha$ ($\alpha=p,n$) are the
Lagrange multipliers for the proton and neutron numbers, chosen so that
$\braket{\hat N_\alpha}=N_\alpha$, where $N_\alpha$ is the target
particle number for species $\alpha$.
In the orthonormal basis, the standard HFB equation for isospin sector
$\alpha$ is
\begin{equation}\label{eq:hfb}
  \widetilde{\mathcal H}\begin{pmatrix}\widetilde U_\mu\\ \widetilde V_\mu\end{pmatrix}
  =E_\mu\begin{pmatrix}\widetilde U_\mu\\ \widetilde V_\mu\end{pmatrix},
  \qquad
  \widetilde{\mathcal H}:=
  \begin{pmatrix}
    \widetilde h-\lambda_\alpha & \widetilde\Delta               \\
    -\widetilde\Delta^*         & -\widetilde h^*+\lambda_\alpha
  \end{pmatrix},
\end{equation}
where $E_\mu$ is the quasiparticle energy. In this basis, the
single-particle Hamiltonian is
$\widetilde h_{kl}:=\left.\partial\braket{H}/\partial\widetilde\rho_{lk}\right|_{\widetilde\kappa}$.
For the independent pairing indices $k<l$, the pairing field is
$\widetilde\Delta_{kl}:=\left.\partial\braket{H}/\partial\widetilde\kappa_{kl}^*\right|_{\widetilde\rho}$.
At the HFB solution, the generalized density satisfies
$[\widetilde{\mathcal H},\widetilde{\mathcal R}]=0$.

The orthonormal and LG fields are related by
$\widetilde h=X^\dagger hX$ and $\widetilde\Delta=X^\dagger\Delta X^*$.
Multiplying Eq.~\eqref{eq:hfb} from the left by
$(\mathcal X^\dagger)^{-1}=\mathcal D \mathcal X$ and using
$U_\mu=X\widetilde U_\mu$ and $V_\mu=X^*\widetilde V_\mu$
gives the HFB equation in the LG basis,\footnote{This is the generalized
  eigenvalue equation for a non-orthogonal basis derived by Nakada
    [Eq.~(A.12) of Ref.~\cite{Nakada2006}], with the overlap factors in the
  chemical-potential terms written explicitly. It can also be obtained
  directly by varying the LG Bogoliubov amplitudes
  subject to the canonical anticommutation conditions.}
\begin{equation}\label{eq:hfb-lg}
  \begin{pmatrix}
    h-\lambda_\alpha D & \Delta                  \\
    -\Delta^*          & -h^*+\lambda_\alpha D^*
  \end{pmatrix}
  \begin{pmatrix}U_\mu\\ V_\mu\end{pmatrix}
  = E_\mu\mathcal D
  \begin{pmatrix}U_\mu\\ V_\mu\end{pmatrix}.
\end{equation}
Let $\mathcal H$ denote the HFB matrix on the left of Eq.~\eqref{eq:hfb-lg}.
Using $\widetilde{\mathcal H}=\mathcal X^\dagger\mathcal H \mathcal X$ and
$\mathcal X\mathcal X^\dagger=\mathcal D^{-1}$, we obtain the LG-basis stationarity condition
$\mathcal D^{-1}\mathcal H\mathcal R=\mathcal R\mathcal H\mathcal D^{-1}$
by multiplying $[\widetilde{\mathcal H},\widetilde{\mathcal R}]=0$
from the left by $\mathcal X$ and from the right by $\mathcal X^\dagger$.

\subsection{Variation of the LG parameters}\label{sec:lg-variation}
We extend the variation of the LG basis in Ref.~\cite{KimuraTaniguchi2024}
from HF to HFB. For molecules, the gradient of the HFB energy with respect
to the positions of atom-centered Gaussian basis functions has been
derived in Ref.~\cite{Kobayashi2014}. We first derive the energy gradient with respect to the
Gaussian centers $\bm z_p$ at fixed widths. The stationarity condition
at fixed average proton and neutron numbers is
\begin{equation}\label{eq:constrained-hfb-energy}
  \delta\left[\braket{H}-\sum_{\alpha=p,n}\lambda_\alpha
    \bigl(\braket{\hat N_\alpha}-N_\alpha\bigr)\right]=0.
\end{equation}

Before evaluating the energy gradient with respect to the Gaussian
centers, we consider how to vary them while keeping the HFB vacuum well defined.
Note that the expectation value $\braket{H}$ is calculated with respect to an HFB vacuum,
and such a vacuum can exist only if $\{\hat\beta_\mu,\hat\beta_\nu\}=0$ is valid
for every pair.
Let us write down the anticommutation relation in the LG basis,
\begin{equation}\label{eq:qp-anticommutation}
  \{\hat\beta_\mu,\hat\beta_\nu\}
  =\bigl(U^\dagger DV^*+V^\dagger D^*U^*\bigr)_{\mu\nu}
  =\bigl(\widetilde U^\dagger(X^\dagger DX)\widetilde V^*
  +\widetilde V^\dagger(X^\dagger DX)^*\widetilde U^*\bigr)_{\mu\nu}.
\end{equation}
Thus, varying the centers at fixed $(U,V)$ changes
$D$ and generally makes the anticommutator nonzero, so the HFB energy
is undefined along this variation.

We therefore keep $(\widetilde U,\widetilde V)$ fixed and vary $X$
so that $X^\dagger DX=1$ remains satisfied.
Differentiating $X^\dagger DX=1$ gives the condition on the variation $dX$,
\begin{equation}\label{eq:center-orthonormality-differential}
  (dX)^\dagger DX+X^\dagger(dD)X+X^\dagger D(dX)=0.
\end{equation}
Here $dD$ is the total differential for variations of the real and
imaginary parts of the centers, so $(dD)^\dagger=dD$. A choice of $dX$
that satisfies Eq.~\eqref{eq:center-orthonormality-differential} is
\begin{equation}\label{eq:center-basis-differential}
  dX=-\frac{1}{2}D^{-1}(dD)X,
\end{equation}
as shown in Appendix~\ref{app:stationary}.
Using Eq.~\eqref{eq:center-basis-differential}, we first differentiate the one-body expectation value in
Eq.~\eqref{eq:one-body-lg},
\begin{equation}\label{eq:center-one-body-differential}
  \begin{aligned}
    \left.d\braket{T}\right|_{\widetilde U,\widetilde V}
     & =\Tr\bigl[(dt)X\widetilde\rho X^\dagger\bigr]
    +\Tr\bigl[t\bigl((dX)\widetilde\rho X^\dagger
    +X\widetilde\rho(dX)^\dagger\bigr)\bigr]         \\
     & =\Tr\bigl[(dt)\rho\bigr]
    -\frac{1}{2}\Tr\bigl[(\rho tD^{-1}+h.c.)\,dD\bigr].
  \end{aligned}
\end{equation}
The first term comes from the change of the matrix
elements $t_{PQ}$, and the second comes from the change of $X$.
Let $\Tr_\alpha$ denote the trace over the isospin block $\alpha$.
The particle-number expectation value is unchanged under this variation,
\begin{equation}\label{eq:center-particle-number-differential}
  \left.d\braket{\hat N_\alpha}\right|_{\widetilde U,\widetilde V}
  =d\Tr_\alpha(D\rho)
  =d\Tr_\alpha(DX\widetilde\rho X^\dagger)
  =d\Tr_\alpha(X^\dagger DX\widetilde\rho)
  =0.
\end{equation}

For the two-body differential, let $\Tr_{12}$ denote the trace over
ordered pairs of single-particle indices, with $(dv)_{PQ,RS}=dv_{PQRS}$.
Differentiating Eq.~\eqref{eq:two-body-lg} gives
\begin{equation}\label{eq:center-two-body-differential}
  \begin{aligned}
    \left.d\braket{V_{\rm 2b}}\right|_{\widetilde U,\widetilde V}
     & =\frac{1}{4}\Tr_{12}\bigl[(dv)
      (2\rho_1\rho_2+\kappa_{12}\kappa_{12}^\dagger)\bigr]
    +\frac12\Tr(2\Gamma\,d\rho+\Delta\,d\kappa^\dagger +\Delta^\dagger d\kappa) \\
     & =\frac{1}{4}\Tr_{12}\bigl[(dv)
      (2\rho_1\rho_2+\kappa_{12}\kappa_{12}^\dagger)\bigr]
    -\frac{1}{2}\Tr\bigl[
      \bigl\{(\rho\Gamma+\kappa\Delta^\dagger)D^{-1}
      +h.c.\bigr\}dD\bigr].
  \end{aligned}
\end{equation}
Here $\rho_i$ acts on particle $i$, and the pairing product has matrix
elements $(\kappa_{12}\kappa_{12}^\dagger)_{RS,PQ}=\kappa_{RS}\kappa_{PQ}^*$.

Adding Eqs.~\eqref{eq:center-one-body-differential} and
\eqref{eq:center-two-body-differential} and using the vanishing
particle-number differential in Eq.~\eqref{eq:center-particle-number-differential}
gives
\begin{equation}\label{eq:center-energy-differential}
  \begin{aligned}
     & \left.d\left[\braket{H}-\sum_{\alpha=p,n}\lambda_\alpha
      \bigl(\braket{\hat N_\alpha}-N_\alpha\bigr)\right]
    \right|_{\widetilde U,\widetilde V}
    =\left.d\braket{T}\right|_{\widetilde U,\widetilde V}
    +\left.d\braket{V_{\rm 2b}}\right|_{\widetilde U,\widetilde V} \\
     & \quad=\left.d\braket{H}\right|_{\rho,\kappa}-\frac{1}{2}\Tr\bigl[
    \bigl((\rho h+\kappa\Delta^\dagger)D^{-1}  + h.c.\bigr)dD\bigr].
  \end{aligned}
\end{equation}
The term $\left.d\braket{H}\right|_{\rho,\kappa}$ collects the changes in $t$
and $v$ at fixed $\rho,\kappa$.
For a density-dependent interaction, the part of $dv$ in
Eq.~\eqref{eq:center-two-body-differential} induced by $d\rho$ enters
$h$ as the rearrangement term.
Since the upper-left block of the LG-basis stationarity condition
$\mathcal D^{-1}\mathcal H\mathcal R=\mathcal R\mathcal H\mathcal D^{-1}$
gives
\begin{equation}\label{eq:center-gradient-g}
  G:=(\rho h+\kappa\Delta^\dagger)D^{-1}
  =D^{-1}(h\rho+\Delta\kappa^\dagger),
\end{equation}
the second term in Eq.~\eqref{eq:center-energy-differential}
is equal to $-\Tr(G\,dD)$.

Finally, we evaluate $\partial D/\partial\bm z_p^*$ to obtain the gradient
of the constrained HFB energy with respect to the Gaussian centers.
Let $r$ and $q$ label the bra and ket Gaussians,
respectively, and let $\sigma,\tau=\uparrow,\downarrow$ label their
corresponding spin states. In each isospin block, the overlap is diagonal in spin,
$D_{r\sigma,q\tau}=d_{rq}\delta_{\sigma\tau}$.
Treating $\bm z_p$ and $\bm z_p^*$ as independent, we differentiate
Eq.~\eqref{eq:overlap} with respect to $\bm z_p^*$. This selects the bra
index $r=p$ and gives
\begin{equation}\label{eq:center-overlap-gradient}
  \frac{\partial D_{r\sigma,q\tau}}{\partial\bm z_p^*}
  =\delta_{rp}\delta_{\sigma\tau}
  \frac{\partial d_{pq}}{\partial\bm z_p^*},\qquad
  \frac{\partial d_{pq}}{\partial\bm z_p^*}
  =-(\bm z_p^*-\bm z_q)d_{pq}.
\end{equation}
Substituting this derivative into the trace gives
\begin{equation}\label{eq:grad-z-hfb}
  \left.
  \frac{\partial}{\partial\bm z_p^*}
  \left[\braket{H}-\sum_{\alpha=p,n}\lambda_\alpha
    \bigl(\braket{\hat N_\alpha}-N_\alpha\bigr)\right]
  \right|_{\widetilde U,\widetilde V}
  =\left.\frac{\partial\braket{H}}{\partial\bm z_p^*}\right|_{\rho,\kappa}
  -\sum_q\frac{\partial d_{pq}}{\partial\bm z_p^*}
  \Tr'(G_{qp}),
\end{equation}
where $\Tr'$ denotes the trace over spin and isospin, and $G_{qp}$ is
the corresponding block of $G$ at fixed Gaussian indices $q$ and $p$.
The first term is the derivative of the matrix elements at fixed
$\rho,\kappa$.
The second term accounts for the changes in $\rho$ and $\kappa$ as $X$ changes.

Finally, we consider the variation of the widths at fixed
$(\widetilde U,\widetilde V)$ and Gaussian centers.
The overlap matrix $D$ does not depend on the widths $\bm\nu$.
We can therefore keep $X$, $\rho$, and $\kappa$ fixed as we vary
the widths, so the average particle numbers remain constant.
Differentiating Eq.~\eqref{eq:hfb-energy} gives the stationarity condition
for the widths,
\begin{equation}\label{eq:width-stationarity}
  \left.\frac{\partial\braket{H}}{\partial\nu_a}\right|_{\widetilde U,\widetilde V,\{\bm z_p\}}
  =\Tr\bigl[(\partial_{\nu_a}t)\rho\bigr]
  +\frac{1}{2}\Tr\bigl[(\partial_{\nu_a}\Gamma)\rho\bigr]
  +\frac{1}{2}\Tr\bigl[(\partial_{\nu_a}\Delta)\kappa^\dagger\bigr]
  =0.
\end{equation}
For a density-dependent interaction, the derivatives of $\Gamma$ and
$\Delta$ include any change of the local density with the widths.

The HFB equation~\eqref{eq:hfb-lg}, the gradient with respect to the
Gaussian centers [Eq.~\eqref{eq:grad-z-hfb}], and the stationarity condition
for the widths [Eq.~\eqref{eq:width-stationarity}] are used in the variational calculation.
In the numerical calculations, we optimize the Bogoliubov amplitudes and
Gaussian centers at fixed widths.

\section{Symmetry restoration and the generator coordinate method}\label{sec:projection}
Symmetry restoration and the GCM require the norm and Hamiltonian
matrix elements between projected HFB states.
Let $\ket{\Phi_i}$ be the intrinsic HFB vacuum at generator coordinate $i$.
We use the standard projectors $P^J_{KK'}$, $P^\pi$, $P^Z$, and $P^N$
for angular momentum, parity, proton number, and neutron number,
respectively \cite{RingSchuck,Robledo2019}.
With $P^{J\pi}_{KK'}:=P^J_{KK'}P^\pi P^Z P^N$, the matrix elements are
\begin{equation}\label{eq:projected-matrices}
  N^{J\pi}_{iK,jK'}=\braket{\Phi_i|P^{J\pi}_{KK'}|\Phi_j},
  \qquad
  H^{J\pi}_{iK,jK'}=\braket{\Phi_i|HP^{J\pi}_{KK'}|\Phi_j}.
\end{equation}
We obtain the energy eigenvalues $E$ and the eigenvectors of mixing
amplitudes $g_{jK'}$ by solving the Hill-Wheeler equation~\cite{HillWheeler1953,GriffinWheeler1957}
$\sum_{jK'}(H^{J\pi}_{iK,jK'}-EN^{J\pi}_{iK,jK'})g_{jK'}=0$.

To evaluate the projected matrices, we define the kernels for the bra
$\bra{\Phi_1}$ and ket $\ket{\Phi_2}$,
\begin{equation}\label{eq:kernels}
  n(R_{\rm sym}):=\braket{\Phi_1|R_{\rm sym}|\Phi_2},
  \qquad
  h(R_{\rm sym}):=\frac{\braket{\Phi_1|HR_{\rm sym}|\Phi_2}}{n(R_{\rm sym})},
\end{equation}
where $R_{\rm sym}:=\Pi^\eta R(\Omega)
e^{i(\varphi_p\hat N_p+\varphi_n\hat N_n)}$ is shorthand for the product
of the parity, spatial rotation, and gauge rotation operators.
The projected matrices in Eq.~\eqref{eq:projected-matrices} are weighted
integrals and sums of $n(R_{\rm sym})$ and $n(R_{\rm sym})h(R_{\rm sym})$.
In order to evaluate the kernels, we apply $R_{\rm sym}$ to the ket, which
yields the HFB vacuum $\ket{\Phi'_2}:=R_{\rm sym}\ket{\Phi_2}$.
By transforming the spatial LGs and the Bogoliubov amplitudes,
$\ket{\Phi'_2}$ is constructed as follows.

\subsubsection*{Transformation of the LGs}
The parity and rotation operators $\Pi^\eta$ and $R(\Omega)$ act on
the spatial LGs of the ket. Their action replaces the argument
$\bm r$ by $(-1)^\eta\mathsf R\bm r$, where $\eta=0,1$ and
$\mathsf R$ is the $3\times3$ rotation matrix for
the Euler angles $\Omega$. With
$\mathsf N:=\operatorname{diag}(\nu_x,\nu_y,\nu_z)$ and
$Z_{pa}:=z_{pa}/\sqrt{\nu_a}$ for $a=x,y,z$, the parameters transform as
\begin{equation}\label{eq:rotated-lg-parameters}
  \mathsf N \mapsto\mathsf R^T\mathsf N\mathsf R,\qquad
  \bm Z_p\mapsto(-1)^\eta\mathsf R^{-1}\bm Z_p,
\end{equation}

\subsubsection*{Transformation of the Bogoliubov amplitudes}
The spin and gauge rotations act on the Bogoliubov amplitudes of the
ket in the fixed spin basis.
Let $\hat a_{p\tau}^{\prime\dagger}$ be a creation operator for a particle
in the transformed spatial LG with index $p$ and spin $\tau$.
The creation operators transform as
\begin{equation}\label{eq:transformed-lg-creation}
  R_{\rm sym}\hat a_{p\sigma}^\dagger R_{\rm sym}^\dagger
  =\sum_\tau\hat a_{p\tau}^{\prime\dagger}
  (B_\alpha)_{\tau\sigma},
  \qquad
  B_\alpha:=e^{i\varphi_\alpha}D^{(1/2)}(\Omega),
\end{equation}
where $D^{(1/2)}(\Omega)$ is the spin-$1/2$ Wigner $D$ matrix and $\alpha$
labels the proton or neutron sector.
Hence, the Bogoliubov amplitudes transform as
\begin{equation}\label{eq:transformed-lg-amplitudes}
  U_{p\tau,\mu}\mapsto\sum_\sigma(B_\alpha)_{\tau\sigma}U_{p\sigma,\mu},
  \qquad
  V_{p\tau,\mu}\mapsto\sum_\sigma(B_\alpha)^*_{\tau\sigma}V_{p\sigma,\mu}.
\end{equation}

Once $\ket{\Phi'_2}$ is constructed, we evaluate the kernels between
$\bra{\Phi_1}$ and $\ket{\Phi'_2}$ using the standard Pfaffian formulas
for HFB overlaps and transition contractions
\cite{Robledo2009,BertschRobledo2012,AvezBender2012,MizusakiOi2012,Robledo2025}.
We obtain the HFB canonical orbitals by diagonalizing the one-body density
matrices in the respective orthonormal bases. Let $C_1$ and $C_2$ be
their LG coefficients. The overlap matrix is
\begin{equation}\label{eq:canonical-overlap}
  O=C_1^\dagger D_{12}C_2,
\end{equation}
where $D_{12}$ is the overlap matrix between the bra and transformed
ket LGs. Inserting $O$ into the Pfaffian formula gives $n(R_{\rm sym})$.
The inverse of the same skew-symmetric matrix
gives the transition density and pairing tensors used with the LG matrix
elements to evaluate $h(R_{\rm sym})$.
Appendix~\ref{app:cm-projected} gives the center-of-mass (c.m.) correction
to the projected kernels.

\section{Numerical calculations}\label{sec:results}
Here, we present numerical examples. In Sec.~\ref{sec:results-oca}, we
revisit the oxygen and calcium isotopes studied in our previous
work~\cite{KimuraTaniguchi2024} and compare with those of
HFB calculations in the HO basis~\cite{HilaireGirod2007}.
In Sec.~\ref{sec:results-octupole}, we show that the LG basis can describe
intrinsic states with broken spatial symmetries, using octupole deformations
in $^{20}$Ne, $^{60}$Ca, and $^{80}$Zr as examples.

We use the Gogny D1S interaction~\cite{DechargeGogny1980,Berger1991} and
subtract the c.m. kinetic energy $T_{\rm cm}$, including its two-body
part. We evaluate the Coulomb exchange term exactly from the two-body matrix
elements, and the pairing field includes the central, spin-orbit,
two-body c.m., and Coulomb contributions.
Appendix~\ref{app:matrix} gives the LG matrix elements.

\subsection{Comparison with HFB calculations in the HO basis}\label{sec:results-oca}
\begin{figure}[htb]
  \centering
  \includegraphics[width=0.9\textwidth]{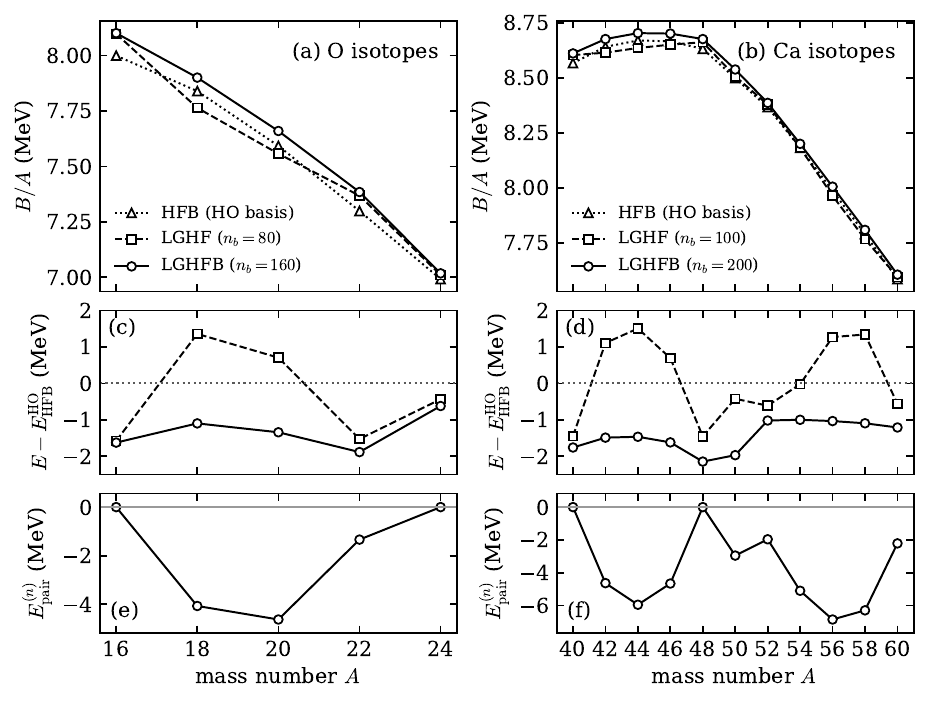}
  \caption{Binding energies of the oxygen (left) and calcium (right) isotopes.
    (a),(b) Binding energy per nucleon.
    (c),(d) Total energy relative to the HFB in the HO basis \cite{HilaireGirod2007}.
    (e),(f) Neutron pairing energy of LGHFB.
    The number of LGs $n_b$ is indicated in panels (a) and (b).}
  \label{fig:oca}
\end{figure}

Figure~\ref{fig:oca}~(a) and (b) show the binding energies per nucleon of
the oxygen and calcium isotopes. To see the differences more clearly, we
plot the total energies relative to the HO-basis HFB results in
Fig.~\ref{fig:oca}~(c) and (d).
In the LGHF calculations, we use 80 LGs for oxygen and 100 for calcium.
We allow the LGs to deform and optimize both their centers and their
widths along the three axes. With this small basis, the LGHF energies
already lie below the HO-basis HFB energies at the neutron (sub)shell
closures $N=8, 16, 20$, and $28$.

In open-shell nuclei, however, the LGHF energies are generally higher
than the HO-basis HFB energies owing to the absence of pairing correlations~\cite{KimuraTaniguchi2024}.
We now include pairing
correlations by LGHFB with $n_b=160$ for oxygen
and 200 for calcium.
With these bases, we obtain energies 0.6-2.1~MeV below the HO-basis HFB
energies for all the isotopes studied, including the open-shell nuclei
  [Fig.~\ref{fig:oca}~(c) and (d)].
Unlike the present calculations, the HO-basis HFB calculations~\cite{HilaireGirod2007}
adopt the Slater approximation for Coulomb exchange and neglect Coulomb
and spin-orbit pairing. These differences account for only 0.1-0.4~MeV
of the energy difference.
The gain in binding from LGHF to LGHFB is largest in nuclei with strong
neutron pairing. The neutron pairing energy reaches $-4.6$~MeV in
$^{20}$O and $-6.9$~MeV in $^{56}$Ca [Fig.~\ref{fig:oca}~(e) and (f)].

\begin{figure}[htb]
  \centering
  \includegraphics[width=0.95\textwidth]{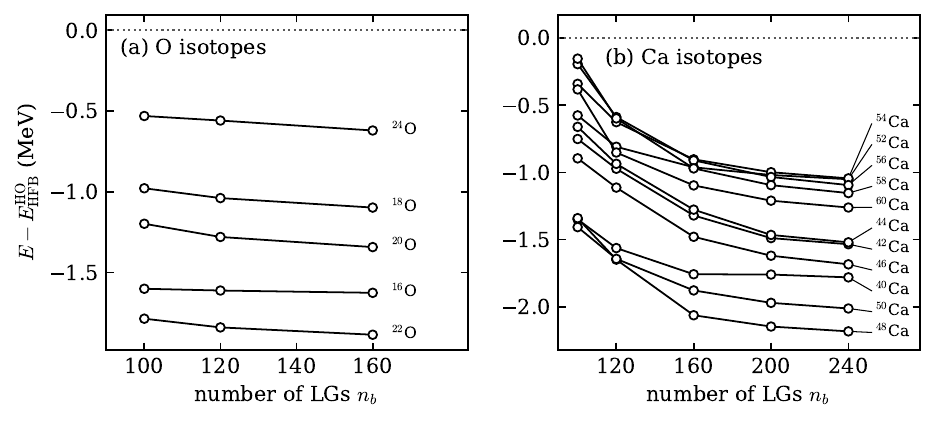}
  \caption{LGHFB energies relative to HO-basis HFB energies
    \cite{HilaireGirod2007} as functions of the number of LGs $n_b$
    for (a) oxygen and (b) calcium isotopes. }
  \label{fig:nb}
\end{figure}
\FloatBarrier

Figure~\ref{fig:nb} shows how the LGHFB energies depend on the number of LGs.
With only 100 LGs, we already obtain lower energies than in the HO-basis
HFB for all isotopes.
The energies continue to decrease, however, as we increase $n_b$,
particularly in the calcium isotopes with strong neutron pairing.
For example, increasing $n_b$ from 160 to 200 lowers the energy of
$^{44}$Ca by 188~keV, compared with only 2~keV for $^{40}$Ca.
We attribute the slow convergence in paired nuclei in part to the absence
of an explicit cutoff in the pairing channel. The finite range of the
central interaction suppresses high-momentum contributions, whereas the
zero-range spin-orbit interaction provides no such cutoff. As the basis
expands, pairing can populate states of increasingly high momentum.
Despite this slow convergence, the optimized LGs yield energies comparable
to the HO-basis HFB results with far fewer spatial orbitals than the
220-364 in a typical HO basis of 10-12 major shells.
This reduction in the single-particle basis is particularly
useful in GCM calculations, where the projected kernels must be evaluated
for each pair of HFB states.

\subsection{Axial and nonaxial octupole deformations}\label{sec:results-octupole}
Since the LG basis imposes no spatial symmetry on the intrinsic state,
it can describe arbitrary nuclear deformations. As an example, we
calculate the energies of $^{20}$Ne, $^{60}$Ca, and
$^{80}$Zr as functions of the octupole deformations $\beta_{30}$ and $\beta_{32}$.

\begin{figure}[tb]
  \centering
  \includegraphics[width=\textwidth]{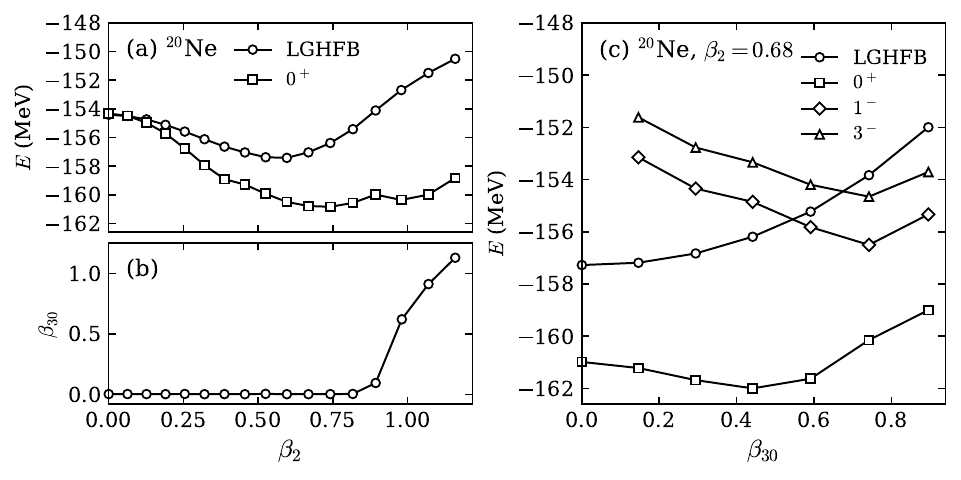}
  \caption{(a) LGHFB and projected $0^+$ energies of $^{20}$Ne as
    functions of the quadrupole deformation $\beta_2$. Only $\beta_2$
    is constrained, and the octupole deformation is optimized in the
    variation ($n_b=140$). (b) Octupole deformation $\beta_{30}$ of the LGHFB states in (a).
    (c) LGHFB and projected $0^+$, $1^-$, and $3^-$ energies as
    functions of the axial octupole deformation $\beta_{30}$ at
    $\beta_2=0.68$ ($n_b=160$). The projected states are also projected onto the
    proton and neutron numbers.}
  \label{fig:octupole-ne}
\end{figure}

\begin{figure}[tb]
  \centering
  \includegraphics[width=0.9\textwidth]{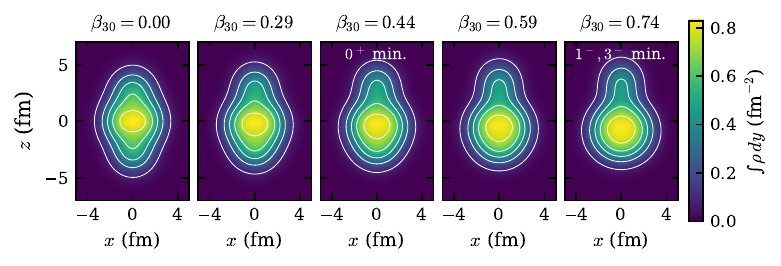}
  \caption{Density distributions of the intrinsic LGHFB states of
    $^{20}$Ne at $\beta_2=0.68$ shown in Fig.~\ref{fig:octupole-ne}~(c).
    The density is integrated along the $y$ axis. The $z$ axis is the
    longest principal axis.}
  \label{fig:octupole-ne-dens}
\end{figure}

We first discuss $^{20}$Ne, whose low-lying states are known to have
$\alpha+{}^{16}$O cluster structure~\cite{HoriuchiIkeda1968,Fujiwara1980,KanadaEnyoHoriuchi1995,Kimura2004},
which has also been studied with nonrelativistic and relativistic
mean-field models~\cite{Ebran2012,Zhou2016,Marevic2018}. We perform LGHFB calculations with
140 LGs, constraining only the quadrupole deformation $\beta_2$.
Because the LG basis imposes no parity symmetry, octupole deformation
can develop spontaneously in this calculation.
Figure~\ref{fig:octupole-ne}~(a) and (b) show the resulting energies and
octupole deformations. The LGHFB energy has a
parity-symmetric minimum at $\beta_2\simeq0.6$. Beyond
$\beta_2\simeq0.9$, the HFB solution switches to an octupole-deformed one;
$\beta_{30}$ grows from 0.09 at $\beta_2=0.89$ to 0.62 at $\beta_2=0.98$.

Projection onto $0^+$ lowers the energy of the octupole-deformed
configurations more than that of the parity-symmetric ones: by 7.7~MeV at $\beta_2=0.98$, compared with 4.5~MeV at
$\beta_2=0.74$. As a result, the $0^+$ energy curve has two minima, at
$\beta_2\simeq0.74$ and 0.98. This suggests that, after projection,
octupole deformation is favored even near the $0^+$ minimum, where the
LGHFB solution is parity symmetric.

To examine this, we constrain the axial octupole deformation
$\beta_{30}$ at $\beta_2=0.68$ with 160 LGs, close to the $0^+$ minimum [Fig.~\ref{fig:octupole-ne}~(c)]. Although the LGHFB energy
increases monotonically with $\beta_{30}$, the projected $0^+$ energy
has its minimum at $\beta_{30}\simeq0.44$, 1.0~MeV below the
parity-symmetric state. The $1^-$ and $3^-$ states favor even
larger octupole deformation and have their minima at
$\beta_{30}\simeq0.74$. Figure~\ref{fig:octupole-ne-dens} shows how the
density changes along this path. As $\beta_{30}$ increases, an
$\alpha$-like cluster develops at one end of the $^{16}$O-like core.

\begin{figure}[tb]
  \centering
  \includegraphics[width=\textwidth]{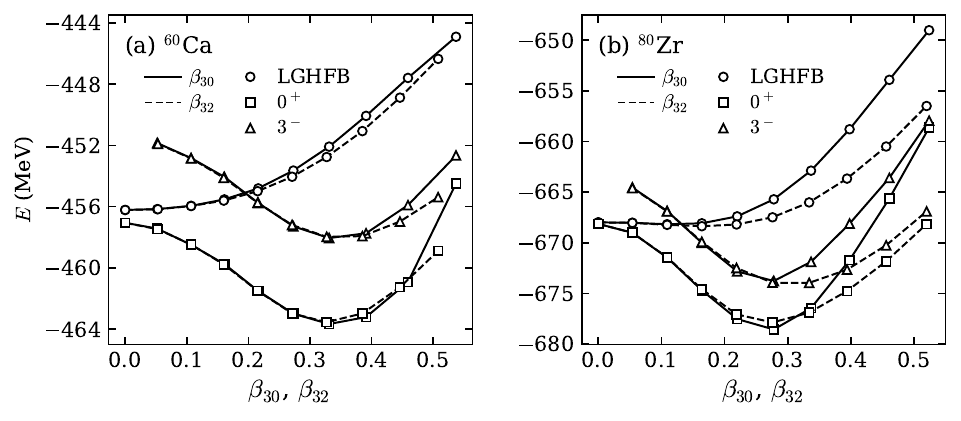}
  \caption{LGHFB and projected energies as functions of the octupole
    deformations $\beta_{30}$ and $\beta_{32}$ ($n_b=160$). The $0^+$ and $3^-$ states are also
    projected onto the proton and neutron numbers.}
  \label{fig:octupole}
\end{figure}

We next turn to the $N=40$ isotones. Around $N=40$, the coupling
between the neutron $p_{3/2}$ and $g_{9/2}$ orbitals, which differ by
$\Delta\ell=\Delta j=3$, can give rise to strong octupole
correlations~\cite{Spieker2022}. Since octupole deformation breaks parity
symmetry~\cite{ButlerNazarewicz1996}, negative-parity states are expected to accompany the $0^+$
state. In particular, a low-lying $3^-$ state is a characteristic
signature of octupole correlations.
As examples, we consider $^{60}$Ca and $^{80}$Zr.
Figure~\ref{fig:octupole} shows the energies before and after projection
onto $0^+$ and $3^-$ along the axial ($Y_{30}$) and nonaxial
($Y_{32}$) octupole modes. For both nuclei, we use 160 LGs and fix the
quadrupole deformation at $\beta_2=0$.

For $^{60}$Ca, Hamamoto et al.~\cite{Hamamoto2001} and Zhou et
al.~\cite{Zhou2003} predicted substantial octupole strength at low energies in
the random-phase approximation (RPA).
In our calculation [Fig.~\ref{fig:octupole}~(a)], the LGHFB energy curves
for the two octupole modes rise monotonically from the spherical minimum.
After projection, however, the $0^+$ and $3^-$ energy curves descend
nearly in parallel to their minima at $\beta_{30}\simeq\beta_{32}\simeq0.33$.
The separation between the $0^+$ and $3^-$ minima is about 5.6~MeV
for both modes, considerably
larger than the excitation energy of 1.91~MeV predicted by Zhou et
al.~\cite{Zhou2003} for the lowest collective $3^-$ state in the RPA.

In $^{80}$Zr, tetrahedral ($Y_{32}$) deformation enhances both the
proton and neutron shell gaps at $Z=N=40$~\cite{Dudek2002}. Mean-field calculations
have consequently predicted a tetrahedral minimum~\cite{Takami1998,Yamagami2001}.
Recently, Xu and Zhao~\cite{Xu2026} attributed an anomaly in the measured
mass differences of the Zr isotopes to this deformation.
On the other hand, the low excitation energy of the $2_1^+$ state
(290~keV) and the large $B(E2;2_1^+\to 0_1^+)$ of
$1910(180)~e^2\,\mathrm{fm}^4$~\cite{Llewellyn2020} indicate strong
quadrupole collectivity. It is therefore of interest to examine how
quadrupole and octupole deformations compete in $^{80}$Zr.

As a first step, we consider octupole deformation at $\beta_2=0$
[Fig.~\ref{fig:octupole}~(b)]. The LGHFB energy has a shallow minimum
along $Y_{32}$ at $\beta_{32}\simeq0.16$. In $^{60}$Ca, the proton
shell closure at $Z=20$ favors a spherical shape, whereas in $^{80}$Zr
both the proton and neutron shell effects favor tetrahedral deformation.
The $Y_{32}$ minimum lies about 0.2~MeV below the $Y_{30}$ minimum.
Projection onto $0^+$, however, reverses this ordering.
Remarkably, both minima lie about 10~MeV below the projected spherical
state. These results are in good agreement with the Gogny D1S
calculations by Tagami et al.~\cite{Tagami2015}.

To establish the role of octupole correlations in the low-lying states
of $^{60}$Ca and $^{80}$Zr, we need large-scale GCM calculations
with both quadrupole and octupole deformations as generator coordinates,
which are now in progress.

\section{Summary}
In this study, we have extended the Hartree-Fock with localized Gaussians
of Ref.~\cite{KimuraTaniguchi2024} to HFB with deformed LGs and to
symmetry restoration. Varying the Gaussian centers changes the overlap
matrix of the basis. To keep the quasiparticle operators canonical, we fix
the Bogoliubov amplitudes in the orthonormal basis and update the
orthonormalization matrix, and we have derived the analytic HFB energy
gradient with respect to the centers, including the contribution from the
changing overlap. For the projections, the overlaps and transition
densities between HFB states defined in different sets of LGs are
evaluated with the Pfaffian formula in the canonical orbitals of each state.

For the oxygen and calcium isotopes with the Gogny D1S interaction,
LGHFB with 100 LGs already gives energies below those of HFB in the HO
basis, and the energies with 160 and 200 LGs lie 0.6-2.1~MeV below them.
The convergence is slower in nuclei with strong pairing. The reduced
dimension of the single-particle basis is advantageous for GCM
calculations.
Since the LG basis imposes no spatial symmetry, it describes octupole
shapes without additional assumptions. In $^{20}$Ne, octupole
deformation develops spontaneously at large quadrupole deformation, and
projection onto $0^+$ favors octupole-deformed configurations with an
$\alpha+{}^{16}$O-like density. In $^{60}$Ca and $^{80}$Zr, projection
changes the energy landscape along the axial and nonaxial octupole modes;
in $^{80}$Zr, it reverses the ordering of the $Y_{30}$ and $Y_{32}$ minima.

GCM calculations with quadrupole and octupole deformations as generator
coordinates are in progress and will be reported in a forthcoming paper.
The present LGHFB states can also serve as reference states for
many-body perturbation theory and as initial states for time-dependent
calculations.

\section*{Acknowledgment}
This work was supported by JSPS KAKENHI Grant Nos.~JP26K00703
and JP25H00641, by the RIKEN TRIP initiative (Nuclear Transmutation),
and by the National Research Foundation of Korea (NRF) funded by the
Ministry of Science and ICT (TOPTIER, RS-2024-00436392).
We acknowledge the Multidisciplinary Cooperative Research Program in CCS,
University of Tsukuba (MCRP). The numerical calculations were performed
using computational resources provided through the MCRP.

\appendix
\section{Matrix elements between localized Gaussians of different widths}\label{app:matrix}
We rewrite a deformed LG with a general width matrix $\mathsf N$ as
\begin{equation}\label{eq:general-lg}
  \braket{\bm r|p}
  =\left(\frac{8\det\mathsf N}{\pi^3}\right)^{1/4}
  \exp\left\{-(\bm r-\bm Z_p)^T\mathsf N(\bm r-\bm Z_p)\right\},
\end{equation}
where $\mathsf N$ is real, symmetric, and positive definite.
We denote the bra and ket width matrices by $\mathsf N_1$ and $\mathsf N_2$, respectively.
We introduce the following quantities,
\begin{equation}\label{eq:width-matrices}
  \begin{gathered}
    \mathsf N_{12}:=\mathsf N_1+\mathsf N_2,\qquad
    \mathsf M_{12}:=\mathsf N_1\mathsf N_{12}^{-1}\mathsf N_2,\\
    \bm Z_{pq}:=\bm Z_p^*-\bm Z_q,\qquad
    \bm X_{pq}:=\mathsf N_{12}^{-1}\bigl(\mathsf N_1\bm Z_p^*+\mathsf N_2\bm Z_q\bigr).
  \end{gathered}
\end{equation}
The product of the bra and ket LGs is a Gaussian with the width matrix $\mathsf N_{12}$,
\begin{equation}\label{eq:gaussian-product}
  \braket{p|\bm r}\braket{\bm r|q}
  =d_{pq}\frac{(\det \mathsf N_{12})^{1/2}}{\pi^{3/2}}
  \exp\left\{-(\bm r-\bm X_{pq})^T\mathsf N_{12}(\bm r-\bm X_{pq})\right\},
\end{equation}
where the overlap is
\begin{equation}\label{eq:gaussian-general-overlap}
  d_{pq}=\frac{[\det(2\mathsf N_1)\det(2\mathsf N_2)]^{1/4}}{(\det \mathsf N_{12})^{1/2}}\exp\left[-\bm Z_{pq}^T\mathsf M_{12}\bm Z_{pq}\right].
\end{equation}
If $\mathsf N_1=\mathsf N_2=\operatorname{diag}(\nu_a)$, $d_{pq}$ reduces to Eq.~\eqref{eq:overlap}.
With spin and isospin included explicitly, the basis states are
$\ket{p\sigma\alpha}=\ket{p}\otimes\ket{\sigma}\otimes\ket{\alpha}$, where
$\sigma=\uparrow,\downarrow$ and $\alpha=p,n$.
The full overlap matrix is $d\otimes 1_{\rm spin}\otimes 1_{\rm isospin}$.

\noindent\textit{One-body operators.}\quad
From the mean and variance of Eq.~\eqref{eq:gaussian-product}, the matrix elements of
the position, momentum and kinetic energy $t=\bm p^2/2m$ are
\begin{align}
  \braket{p|\bm r|q}   & =\bm X_{pq}d_{pq},                                                                              &
  \braket{p|r_a r_b|q} & =\left[X_{pq,a} X_{pq,b}+\tfrac12(\mathsf N_{12}^{-1})_{ab}\right]d_{pq},\label{eq:position-me}   \\
  \braket{p|\bm p|q}   & =2i\hbar\,\mathsf M_{12}\bm Z_{pq}d_{pq},                                                       &
  \braket{p|t|q}       & =\frac{\hbar^2}{m}\bigl[\operatorname{tr}\mathsf M_{12}
    -2\bm Z_{pq}^T\mathsf M_{12}^2\bm Z_{pq}\bigr]d_{pq}.\label{eq:momentum-me}
\end{align}

\medskip\noindent\textit{Gaussian two-body interaction.}\quad
For the Gaussian interaction $v(\bm r_1-\bm r_2)=\exp(-|\bm r_1-\bm r_2|^2/\mu^2)$ of the central and Coulomb terms, the matrix element which is not antisymmetrized is
\begin{equation}\label{eq:gaussian-two-body}
  \braket{pq|v|rs}
  =d_{pr}d_{qs}\left[\frac{\det\mathsf N_{12}}{\det(\mathsf N_{12}+2\mu^{-2})}\right]^{1/2}
  \exp[-\bm Z_{pqrs}^T\Theta\bm Z_{pqrs}],
\end{equation}
where $\bm Z_{pqrs}:=\bm X_{pr}-\bm X_{qs}$ and
$\Theta:=\mathsf N_{12}(\mathsf N_{12}+2\mu^{-2})^{-1}\mu^{-2}$.

We approximate the Coulomb interaction between protons by a sum of Gaussians,
\begin{equation}\label{eq:coulomb}
  \frac{e^2}{r}\simeq e^2\sum_{n=1}^{6}v_n\exp\left(-\frac{r^2}{\mu_n^2}\right).
\end{equation}
Table~\ref{tab:coulomb-parameters} lists the strengths $v_n$ and ranges
$\mu_n$ fitted to the exact Coulomb energy between two Gaussian wave
packets. For widths $0.10\leq\nu\leq 0.40\,\mathrm{fm}^{-2}$ and
separations up to $20\,\mathrm{fm}$, the relative error is less than
$1.5\times10^{-4}$.

\begin{table}[tb]
  \centering
  \caption{Parameters of the six-Gaussian Coulomb approximation in Eq.~\eqref{eq:coulomb}.}
  \label{tab:coulomb-parameters}
  \begin{tabular}{c r@{\ensuremath{.}}l r@{\ensuremath{.}}l}
    \hline
    $n$ & \multicolumn{2}{c}{$v_n\;(\mathrm{fm}^{-1})$}
          & \multicolumn{2}{c}{$\mu_n\;(\mathrm{fm})$}                                                                                    \\
    \hline
    1     & $6$                                           & $1410715306980420\times10^{-2}$ & $3$ & $7145901804799813\times10^{1}$  \\
    2     & $7$                                           & $0452160483686850\times10^{-2}$ & $1$ & $1830288506467344\times10^{1}$  \\
    3     & $9$                                           & $6387117394939530\times10^{-2}$ & $6$ & $3839242506050900\times10^{0}$  \\
    4     & $1$                                           & $6428250540924940\times10^{-1}$ & $3$ & $7415835200372120\times10^{0}$  \\
    5     & $3$                                           & $7936490203224600\times10^{-1}$ & $2$ & $0512118182859530\times10^{0}$  \\
    6     & $1$                                           & $8625406748272080\times10^{0}$  & $8$ & $1416298431796000\times10^{-1}$ \\
    \hline
  \end{tabular}
\end{table}

\medskip\noindent\textit{Zero-range spin-orbit interaction.}\quad
The zero-range spin-orbit term of the Gogny interaction is
\cite{KimuraTaniguchi2024}
\begin{equation}\label{eq:spin-orbit-operator}
  v_{\rm LS}=iW_{\rm LS}(\bm\sigma_1+\bm\sigma_2)\cdot
  \bigl[
    \overleftarrow{\bm\nabla}_{12}\times
    \delta(\bm r_1-\bm r_2)\overrightarrow{\bm\nabla}_{12}
    \bigr],
\end{equation}
where $W_{\rm LS}$ is the spin-orbit strength and $\bm\sigma_i$ is
the vector of Pauli matrices for particle $i$.
The relative gradient $\bm\nabla_{12}:=(\bm\nabla_1-\bm\nabla_2)/2$
acts on the bra or ket as indicated by the arrow. The spatial matrix
element multiplying $\bm\sigma_1+\bm\sigma_2$ is
\begin{equation}\label{eq:spin-orbit}
  \begin{aligned}
    \bm v_{pqrs}
               & =iW_{\rm LS}\frac{(\det \mathsf N_{12})^{1/2}}{(2\pi)^{3/2}}
    (\bm V_{pq}\times\bm V_{rs})d_{pr}d_{qs}\exp\left[-\tfrac12\bm Z_{pqrs}^T\mathsf N_{12}\bm Z_{pqrs}\right], \\
    \bm V_{pq} & :=\mathsf N_1(\bm Z_p^*-\bm Z_q^*),\qquad
    \bm V_{rs}:=\mathsf N_2(\bm Z_r-\bm Z_s),
  \end{aligned}
\end{equation}
Combining this vector with the spin matrix elements gives
\begin{equation}\label{eq:spin-orbit-spinor}
  \braket{p\sigma_1,q\sigma_2|v_{\rm LS}|r\sigma_3,s\sigma_4}
  =\bm v_{pqrs}\cdot
  \bigl(\bm\sigma_{\sigma_1\sigma_3}\delta_{\sigma_2\sigma_4}
  +\delta_{\sigma_1\sigma_3}\bm\sigma_{\sigma_2\sigma_4}\bigr),
\end{equation}
where $\bm\sigma_{\sigma\tau}:=\braket{\sigma|\bm\sigma|\tau}$.

\medskip\noindent\textit{Density-dependent term.}\quad
The density-dependent term of the Gogny interaction is
\begin{equation}\label{eq:density-force}
  v_{\rm DD}=t_3(1+x_0P_\sigma)\delta(\bm r_1-\bm r_2)
  \rho^\alpha\left(\frac{\bm r_1+\bm r_2}{2}\right),
\end{equation}
where $P_\sigma$ is the spin exchange operator, $\rho(\bm r)$ is the
nucleon density, and $t_3$, $x_0$, and $\alpha$ are the D1S parameters.

\begin{samepage}
  Let $\rho^{12}$ be the transition density matrix in the LG basis,
  normalized by the overlap $\braket{\Phi_1|\Phi'_2}$.
  Equation~\eqref{eq:gaussian-product} then gives the local mixed density,
  \begin{equation}\label{eq:local-mixed-density}
    \begin{aligned}
      \rho^{12}(\bm r)
       & =\sum_{pq\sigma\tau}\rho^{12}_{q\sigma\tau,p\sigma\tau}
      \braket{p|\bm r}\braket{\bm r|q}                           \\
       & =\frac{(\det\mathsf N_{12})^{1/2}}{\pi^{3/2}}
      \sum_{pq\sigma\tau}\rho^{12}_{q\sigma\tau,p\sigma\tau}d_{pq}
      \exp\left[-(\bm r-\bm X_{pq})^T\mathsf N_{12}(\bm r-\bm X_{pq})\right].
    \end{aligned}
  \end{equation}
\end{samepage}
Here $\tau=p,n$ labels the nucleon species.
In the projected kernels, this mixed density replaces $\rho(\bm r)$ in
Eq.~\eqref{eq:density-force}~\cite{Anguiano2001}.
We evaluate the density-dependent term on a cubic mesh of spacing $h$
in the coordinates $\bm\zeta:=(\mathsf N_{12}/2)^{1/2}\bm r$, in which
each Gaussian is isotropic.
In the scaled coordinates, the width derivative of the density-dependent
energy $E_{\rm DD}$ is proportional to the energy itself,
\begin{equation}\label{eq:dd-width-derivative}
  \nu_a\frac{\partial E_{\rm DD}}{\partial\nu_a}
  =\frac{1+\alpha}{2}E_{\rm DD},
\end{equation}
which reduces the computational cost.
The same coordinate scaling can be used to differentiate the spin-orbit
term with respect to the widths.

\section{Derivation of the HFB gradient}\label{app:stationary}
A choice of $dX$ satisfying Eq.~\eqref{eq:center-orthonormality-differential}
can be obtained as follows. Substituting $dX=XA$ and using
$X^\dagger DX=1$ gives
\begin{equation}\label{eq:hfb-basis-variation-condition}
  A^\dagger+A=-X^\dagger(dD)X.
\end{equation}
Since $dD$ is Hermitian, we can choose $A=-X^\dagger(dD)X/2$.
Then $XX^\dagger=D^{-1}$ gives Eq.~\eqref{eq:center-basis-differential}.
An arbitrary anti-Hermitian can be added to $A$, but it does not change the HFB
solution.

The matrix $G$ in Eq.~\eqref{eq:center-gradient-g} can be written in a
compact form using the generalized density matrix.
The LG stationarity condition below Eq.~\eqref{eq:hfb-lg} and
Eq.~\eqref{eq:generalized-density-lg-relation} give
\begin{equation}\label{eq:short-gradient-projector}
  \mathcal R\mathcal H\mathcal R
  =\mathcal R\mathcal D(\mathcal D^{-1}\mathcal H\mathcal R)
  =\mathcal R\mathcal D\mathcal R\mathcal H\mathcal D^{-1}
  =\mathcal R\mathcal H\mathcal D^{-1}.
\end{equation}
The upper-left block yields
$G=(\mathcal R\mathcal H\mathcal R)_{11}+\lambda_\alpha\rho$.
Expanding this block and using
$\rho D\rho+\kappa D^*\kappa^\dagger=\rho$ from
Eq.~\eqref{eq:generalized-density-lg-relation} gives
\begin{equation}\label{eq:hfb-gradient-g-expanded}
  G=\rho h\rho-\kappa h^*\kappa^\dagger
  +2\lambda_\alpha\kappa D^*\kappa^\dagger
  +\rho\Delta\kappa^\dagger+\kappa\Delta^\dagger\rho.
\end{equation}
In the HF limit, $G=\rho h\rho$, as in Ref.~\cite{KimuraTaniguchi2024}.

\section{Center-of-mass correction to the projected kernels}\label{app:cm-projected}
In LG-HF(B), the c.m. and intrinsic motions do not separate in general.
To remove the c.m. contribution, we approximate each state by a product of
a deformed Gaussian c.m. wave function and an intrinsic wave function,
a factorization that is exact in deformed-basis AMD~\cite{Kimura2004},
\begin{equation}\label{eq:cm-factorization}
  \ket{\Phi}\simeq \ket{\Phi^{\rm cm}}\otimes\ket{\Phi^{\rm int}},
  \qquad
  \braket{\bm R|\Phi^{\rm cm}}
  =\left[\frac{\det(2\mathsf W)}{\pi^3}\right]^{1/4}
  \exp(-\bm R^T\mathsf W\bm R).
\end{equation}
With this assumption, we remove the c.m. contribution by dividing the norm
kernel $n(R_{\rm sym})$ and the intrinsic Hamiltonian kernel
$n(R_{\rm sym})h(R_{\rm sym})$ by the c.m. overlap before integrating over
the projection angles. The c.m. overlap is
\begin{equation}\label{eq:cm-overlap}
  n_{\rm cm}(\Omega):=
  \braket{\Phi^{\rm cm}_1|R(\Omega)|\Phi^{\rm cm}_2}=
  \frac{[\det(2\mathsf W_1)\det(2\mathsf W'_2)]^{1/4}}
  {[\det(\mathsf W_1+\mathsf W'_2)]^{1/2}},
  \qquad
  \mathsf W'_2:=\mathsf R(\Omega)^T\mathsf W_2\mathsf R(\Omega).
\end{equation}
Here $\mathsf W_1$ and $\mathsf W_2$ are the c.m. width matrices of the
bra and ket, respectively, and $\mathsf W'_2$ is that
of the ket after rotation by $\Omega$.

We now determine $\mathsf W_1$ and $\mathsf W_2$. The c.m. position and momentum covariances in $\ket{\Phi}$ give the two width estimates,
\begin{equation*}
  \mathsf W_R:=\frac{1}{4}[\braket{\delta\bm R\,\delta\bm R^T}]^{-1},
  \qquad
  \mathsf W_P:=\frac{\braket{\delta\bm P\,\delta\bm P^T}}{\hbar^2}.
\end{equation*}
The two estimates are identical if the c.m. wave function is a real deformed
Gaussian. We therefore take their matrix geometric mean as the width,
\begin{equation}\label{eq:cm-geometric-width}
  \mathsf W=\mathsf W_R^{1/2}
  \bigl(\mathsf W_R^{-1/2}\mathsf W_P
  \mathsf W_R^{-1/2}\bigr)^{1/2}
  \mathsf W_R^{1/2}.
\end{equation}
We can assess the Gaussian approximation by how much the uncertainty product
$\braket{(\delta R_a)^2}\braket{(\delta P_a)^2}$ exceeds its minimum
$\hbar^2/4$ along each principal axis $a$ of $\mathsf W$.

\let\doi\relax
\bibliographystyle{ptephy}
\bibliography{references}

\end{document}